\documentclass[aip,apl,amsmath,amssymb,reprint]{revtex4-2}
\usepackage{graphicx} % Required for inserting images
\usepackage{amsmath}
\usepackage{amssymb}
\usepackage{bm}
\usepackage{verbatim}
\usepackage{subdepth}
\usepackage{float}
\usepackage{capt-of}
\usepackage{dcolumn}% Align table columns on decimal point
\usepackage[pdftex,
    pdflang={en-US},
    colorlinks = true,
    linkcolor = blue,
    urlcolor  = blue,
    citecolor = blue,
    anchorcolor = blue,
    pdfauthor={Matthew Bruenning, Amarnath Chakraborty, and Pontus Laurell},
    pdftitle={Benchmarking SKQD}]{hyperref}

\usepackage{quantikz}
\usepackage{xcolor}

\makeatletter
\def\@email#1#2{%
 \endgroup
 \patchcmd{\titleblock@produce}
  {\frontmatter@RRAPformat}
  {\frontmatter@RRAPformat{\produce@RRAP{*#1\href{mailto:#2}{#2}}}\frontmatter@RRAPformat}
  {}{}
}%
\makeatother

\begin{document}
\title{Benchmarking sample-based Krylov quantum diagonalization for Hubbard models on near-term superconducting quantum computers}

\author{Matthew Bruenning}
\thanks{These authors contributed equally to this work.}
\affiliation{Department of Physics and Astronomy, University of Missouri, Columbia, Missouri 65211, USA}
%\affiliation{MU Quantum Innovation Center, University of Missouri, Columbia, Missouri 65211, USA}

\author{Amarnath Chakraborty}
\thanks{These authors contributed equally to this work.}
\affiliation{Department of Physics and Astronomy, University of Missouri, Columbia, Missouri 65211, USA}
%\affiliation{MU Quantum Innovation Center, University of Missouri, Columbia, Missouri 65211, USA}
\affiliation{Center for Theoretical Physics (CTP), Seoul National University, Seoul 08826, Korea}

\author{Pontus Laurell}
\email{plaurell@missouri.edu}
\affiliation{Department of Physics and Astronomy, University of Missouri, Columbia, Missouri 65211, USA}
%\affiliation{MU Quantum Innovation Center, University of Missouri, Columbia, Missouri 65211, USA}
\affiliation{Materials Science and Engineering Institute, University of Missouri, Columbia, Missouri 65211, USA}

\date{\today}

\begin{abstract}
Quantum computing offers promising routes towards solving interacting many-body problems at scales beyond the reach of conventional computational methods. Sample-based Krylov Quantum Diagonalization (SKQD) has recently emerged as a hybrid quantum algorithm suitable for lattice models, and has been successfully applied to quantum spin and Schwinger models. We present a systematic benchmarking study of SKQD applied to the half-filled one-dimensional Fermi-Hubbard model, using IBM superconducting quantum devices. For system sizes up to ten electron sites (20 qubits), we benchmark the SKQD ground state energy against classical Lanczos diagonalization, finding agreement within numerical precision at small sizes when the dimension of the sampled subspace is equal to the dimension of the entire Hilbert space. From state-vector simulations, we recover $97\%$ of the ground-state energy while diagonalizing in a subspace half the size of the full Hilbert space for the 8-site lattice chain. Using quantum hardware, the same sized subspace recovers only $83\%$. This 14-percentage-point hardware gap widens with system size as circuit depth and noise grow. Using Approximate Quantum Compilation to reduce the number of two-qubit gates, we show that shallower circuits improve convergence toward the exact ground-state energy as the subspace dimension increases. Based on hardware analysis, we construct a scalability forecast for Fermi–Hubbard quantum simulation, providing a concrete road map toward quantum advantage for correlated-electron materials.
\end{abstract}

\maketitle

\section{Introduction}\label{sec:intro}
Quantum simulation \cite{Feynman1982, RevModPhys.86.153} of materials and molecules are among the most compelling near-term applications of quantum computers\cite{RevModPhys.94.015004,Clinton2024QC,Fauseweh2024,Alexeev2024QCHPC,Alexeev2025ACS,dalzell2025survey,Kim2026energymaterials}. Quantum computing is of particular interest for strongly correlated systems, whose simulation on classical computers is ultimately hindered by the exponential growth of the Hilbert space with respect to the number of considered degrees of freedom. Quantum computers are inherently able to address this ``exponential wall'', but realizing their promise also requires both appropriate quantum algorithms, and sufficiently capable and noise-resistant hardware. Forward-looking benchmarking on current noisy intermediate-scale quantum (NISQ) devices helps assess what calculations are currently feasible, and when practical quantum utility may be reached for specific classes of problems.

State-of-the art numerical methods for obtaining ground states of strongly correlated lattice models on classical computers include i) Lanczos and exact diagonalization methods,\cite{Dagotto1994, Koch2011} ii) density matrix renormalization group (DMRG) and tensor network techniques,\cite{Schollwock2011, Xiang2023} iii) quantum Monte Carlo (QMC)~\cite{Becca2017}, and iv) neural quantum states (NQS) \cite{Carleo2017, Lange_2024}. Each method has its advantages and disadvantages: The Lanczos method is numerically exact, but limited to small system sizes. DMRG and tensor networks are particularly suited to low-dimensional systems where numerically exact results can be reached for large system sizes, but the performance suffers for highly entangled states. QMC can reach large sizes also in higher-dimensional systems, but sign problems render the method unsuitable to many problems of interest\cite{PhysRevLett.94.170201}. NQS methods utilize neural networks to efficiently compress variational wave functions and have proven capable of reaching large system sizes \cite{AoChen2024}, but involve costly training and may face fundamental scaling limitations for highly entangled states \cite{Nisarga2026}.

These limitations combined with ongoing progress in quantum Hamiltonian simulation \cite{Stanisic2022, Fauseweh2024, King2025, Robledo-Moreno2025, Yoshioka2025, alam2025hubbarddynamics, Chowdhury2026, hartnett2026qctrl} and response-function calculations \cite{PhysRevA.111.022442, Lee2026QCneutrons} motivate considering quantum computing approaches for ground state calculations in more detail. Since the optimal quantum algorithm can depend on the hardware platform, we focus here on superconducting gate-based quantum computers. Several relevant quantum algorithms have been introduced in the literature, including i) quantum phase estimation (QPE),\cite{PhysRevLett.83.5162} ii) the variational quantum eigensolver (VQE),\cite{Peruzzo2014, Tilly2022} iii) and sampling-based quantum diagonalization methods \cite{Robledo-Moreno2025, yu2025skqd}. QPE is considered a long-term method, more suitable to future fault-tolerant quantum computers \cite{Alexeev2025ACS, PhysRevX.15.021057}. VQE has attracted much attention in quantum chemistry \cite{Kandala2017, Google2020}, but tends to converge slowly for large lattice systems in strongly correlated regimes \cite{Tilly2022, Alvertis2025classicalbenchmarks, Jones_2025}. The sampling-based methods are hybrid algorithms that separate the quantum sampling task from the classical diagonalization, enabling significantly shorter per-job circuit depths and higher resilience to noise.

Among the sampling-based methods, sample-based Krylov quantum diagonalization (SKQD) has been proposed as particularly suitable to correlated lattice systems \cite{yu2025skqd}. It has been found to yield highly accurate ground state energies of quantum spin systems such as the transverse-field Ising model \cite{yu2025skqd} and Heisenberg models \cite{Misciasci2026, brooks2026skqd}, as well as the Schwinger lattice gauge theory model \cite{rosanowski2025skqd} and Anderson impurity models \cite{yu2025skqd}. Conceptually, SKQD is a hybrid method: a quantum processor is used to sample a set of important basis states, and a classical solver is used to diagonalize the Hamiltonian projected onto that smaller subspace. Hence, the classical cost is mainly determined by the size of the sampled subspace. Reliable results require an initial state with good overlap with the true ground state, and the algorithm has been found to be efficient when the true ground state can be well-described by a manageable (not exponentially large) subset of the full Hilbert space \cite{piccinelli2025sqdrift}.

In this work, we consider quantum simulation of the one-band Fermi-Hubbard model as a paradigmatic example of strongly correlated electron systems \cite{Hubbard1963, Auerbach1994, Arovas2022, Qin2022Hubbard}. Despite only including kinetic energy and on-site Coulomb repulsion terms, this model is widely applied in the description of Mott insulators, a variety of magnetic phases, and high-temperature cuprate superconductivity \cite{Arovas2022, Dagotto1994}. Analytical solutions exist for the ground state in one and infinite dimensions, while numerical methods are indispensable for the two- and three-dimensional problems as well as many properties in the one-dimensional model \cite{Qin2022Hubbard, LeBlanc2015, dalzell2025survey}. Classical Lanczos diagonalization becomes intractable beyond roughly $20$--$24$ sites \cite{Koch2011}, while QMC (at least at half-filling \cite{SciPostPhys.18.2.055}) and DMRG methods (especially in quasi-one-dimensional geometries) remain viable much further. Clearly, quantum utility is more likely away from these limits. Nevertheless, for simplicity and benchmarking purposes, we work at half-filling and in one dimension where the classical numerical methods are very strong and allow careful verification of results.

Early quantum-computing demonstrations have addressed short one-dimensional Hubbard chains and small two-by-four plaquettes using VQE-type methods~\cite{PhysRevB.102.235122, Stanisic2022}. However, full VQE
optimization on noisy hardware is impractical at scale: iterative
minimization requires prohibitively many quantum evaluations, and gradient
landscapes are corrupted by hardware noise. Furthermore, the error in the ground state energy has been found to plateau for larger system sizes and stronger electronic correlations \cite{Alvertis2025classicalbenchmarks}. 
Recently, sample-based quantum diagonalization (SQD) was also employed to spin-asymmetric Fermi-Hubbard models in the large-$U$ limit \cite{yeteraydeniz2026hubbard}, using an approach that is unlikely to extend to arbitrary coupling and filling.

These developments---together with the recent introduction of approximate quantum compilation (AQC) \cite{RobertsonAQC}---motivate the present systematic hardware study of SKQD \cite{yu2025skqd} applied to the (spin-symmetric) Fermi-Hubbard model. AQC serves as a way to reduce the circuit depth of the Trotterized evolution internal to the SKQD algorithm, thereby reaching larger system sizes than otherwise possible.  We examine four system sizes (8, 12, 16, and 20 qubits) on IBM superconducting devices, employing SKQD as the primary hardware workhorse, and AQC-compressed SKQD as our circuit-depth reduction strategy. We demonstrate that SKQD can reasonably approximate the ground state energy in a substantially size-reduced Hilbert space,
however there is a distinct difference in the performance of the algorithm using state vector simulations versus actual quantum hardware. We show that a reduction in two qubit gate count, via AQC, can improve the convergence towards the ground state energy as the subspace dimension grows. We also construct forward-looking projections for the algorithm's performance on upcoming quantum hardware.

The remainder of this article is organized as follows. Sec.~\ref{sec:model} reviews the model and the SKQD algorithm, and discusses details of the implementation. Sec.~\ref{sec:results} presents the benchmarking results. Sec.~\ref{sec:discussion} discusses the hardware and scaling limitations of SKQD, as well as opportunities for further development. It also provides a projection of future performance of SKQD on the Fermi-Hubbard model, based on industry hardware roadmaps. Finally, Sec.~\ref{sec:conclusions} summarizes the conclusions and implications.

\section{Model and Implementation}\label{sec:model}
The Fermi-Hubbard model is given by
\begin{equation}
\hat{H}
=
-t
\sum_{\langle i,j\rangle,\sigma}
\left(
\hat{c}_{i\sigma}^{\dagger}\hat{c}_{j\sigma}
+
\hat{c}_{j\sigma}^{\dagger}\hat{c}_{i\sigma}
\right)
+
U
\sum_i
\hat{n}_{i\uparrow}\hat{n}_{i\downarrow},
\label{eq:hubbard}
\end{equation}
where \(\hat{c}_{i\sigma}^{\dagger}\) and \(\hat{c}_{i\sigma}\) are the electron creation and annihilation operators, respectively, acting on lattice site $i$ and for spin $\sigma$. The hopping strength is $t$, and $U$ is the Hubbard interaction strength, representing on-site Coulomb density-density interactions, with $n_{i\sigma}=\hat{c}_{i\sigma}^{\dagger}\hat{c}_{i\sigma}^{\vphantom\dagger}$ being the number operator. The model effectively describes interacting electrons in narrow bands or in the atomic limit. Despite its apparent simplicity, the competition between kinetic and interaction terms gives rise to complex many-body states that challenge classical computational techniques. In this work we specialize to the intermediate coupling $U/t=4$, which is in-between weak and strong coupling, and also near crossovers in several quantities\cite{PhysRevB.106.085110}.

Unlike lattice spin-1/2  Hamiltonians, each site must be mapped to (at least) two qubits due to the enlarged one-site Hilbert space. For a lattice with $L$ sites, there are $2L$ possible orbitals, corresponding to $2^{2L}=4^L$ basis states spanning the many-body Hilbert space. In this work, we only consider systems of even length at half-filling (i.e. $N_e=L$ electrons for $L$ sites), where the ground-state is known to be in the zero-magnetization sector \cite{Auerbach1994, PhysRevLett.62.1201}. Equivalently, under conventional mapping methods, the Hamming weight of the state evaluated in the computational basis is equal to $L/2$. Considering these constraints, the number of basis states becomes \(D_{H} = \binom{L}{L/2}^2\).

SKQD offers a way to reduce the classical resources required for the diagonalization process by sampling bitstrings from a quantum circuit and projecting the Hamiltonian onto this subspace, called the Krylov space (\(S_K\)). This algorithm also offers a convergence guarantee, provided that the initial state has a polynomial overlap with the ground state of the system \cite{yu2025skqd}. In this work, we choose the N\'eel state as our initial state, as it is known to be a reasonable variational state in the strong-coupling limit. The Krylov space is constructed by repeatedly time evolving the initial state, $\left| \psi_0\right\rangle$, resulting in
\begin{equation}
\ S_K = \left\{\left|\psi_0\right\rangle,\left|\psi_1\right\rangle,...,\left|\psi_{K-1}\right\rangle\right\},\
\label{eq:krylovspace}
\end{equation}
where
\begin{equation}
    \left|\psi_j\right\rangle = (e^{-i\hat{H}t})^j\left|\psi_0\right\rangle,
\label{eq:time_evol}
\end{equation}
$t$ is a chosen evolution time step, and $K$ is the Krylov dimension. For each $j$ one performs $M$ measurements (or shots) in the computational basis, thereby obtaining a sequence of bitstrings $\chi_j=\left\{ a_{jm}\, \middle|\, m=0,1,\dots,M-1\right\}$. These sequences are combined into a set of all unique bitstrings
\begin{equation}
    B = \mathrm{span} \left\{ \left| a_{jm}\right\rangle:\, j=0,\dots,K-1;\,m=0,\dots,M-1\right\},\label{eq:projectedsubspace}
\end{equation}
which has dimension $D_\mathrm{proj}\leq KM$, and permits the orthonormal basis $B=\left\{ b_j\right\}_{j=0}^{D_\mathrm{proj}-1}$. The original Hamiltonian is then projected onto the $D_\mathrm{proj}\times D_\mathrm{proj}$-dimensional subspace,
\begin{equation}
    H_{ij} = \left\langle b_i\middle|\hat{H}\middle|b_j\right\rangle,   \quad i,j=1,\dots,D_\mathrm{proj},
\end{equation}
which defines an eigenvalue problem that can be solved to determine the approximate ground state energy,
\begin{equation}
    H\mathbf{v}=E\mathbf{v}.
\end{equation}
SKQD is a hybrid algorithm, wherein the Krylov space is constructed using quantum hardware-based sampling, and the eigenvalue problem is diagonalized classically. The core idea is that the subspace-projected problem can be substantially reduced in size compared to the full problem.

Implementing SKQD in a practical hybrid quantum-classical workflow involves choices in a few important areas: i) qubit encoding, ii) Trotterization, iii) sampling, and iv) state filtering. We will elaborate on each in the following paragraphs.

\textit{i) Qubit encoding.} The Hamiltonian in Eq.~\eqref{eq:hubbard} is written in terms of fermionic operators. To represent this Hamiltonian on a quantum processor, it must be expressed as a sum of Pauli strings, since Pauli operators ($X_i=\sigma_i^x$, $Y_i=\sigma_i^y$, $Z_i=\sigma_i^z$) correspond to natural operations in a quantum circuit. 
There are three standard methods for transforming fermionic operators into Pauli operators: the Jordan-Wigner (JW) \cite{Jordan1928, Stanisic2022}, Bravyi-Kitaev \cite{Bravyi2002, Seeley_2012}, and parity transformations \cite{Seeley_2012}. 
For the 1D chain geometry, we observed that the JW transformation yielded the lowest two qubit gate count (see Section~\ref{sec:results}). Hence, we used this mapping method for the majority of the calculations in this work. (We note that other mappings may perform better for higher-dimensional problems.) The JW transformation is specified by
\begin{equation}
    c_i^\dagger = \frac{1}{2}(X_i-iY_i)\otimes_{j<i}Z_i,    \quad
    c_i = \frac{1}{2}(X_i+iY_i)\otimes_{j<i}Z_i.
\end{equation}
The ``string'' of $Z$ operators is needed to preserve the fermionic anticommutation relations, but does increase the circuit depth. Qiskit's SDK\cite{qiskit2024} uses ``block ordering'' to represent the state vector, which minimizes the number of $Z$ operators used.

\begin{figure}[tb]
    \centering
    \includegraphics[width=1\linewidth]{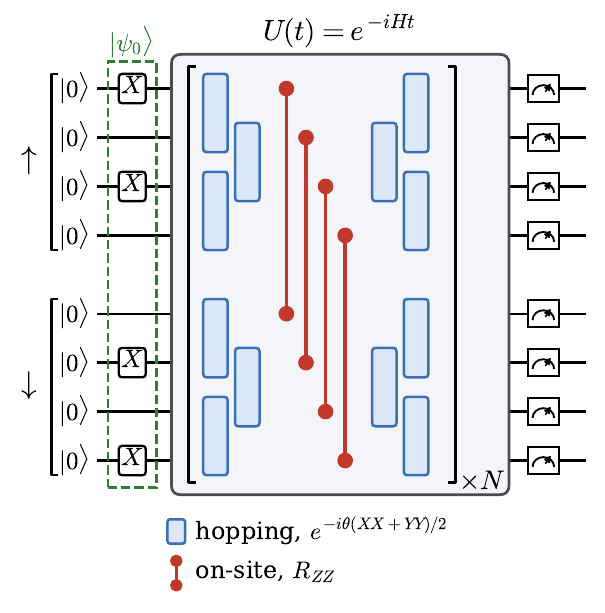}
    \caption{Schematic of quantum circuit for the $L=4$ Hubbard chain. The block ordering of spin states is shown on the left followed by the state preparation circuit, which in our case prepares an N\'eel state, $\left|\psi_0\right\rangle$. This is followed by a representation of the time-evolution operator $U=e^{-iHt}$ for a single Trotter step, repeated $N$ times. The gate operations for hopping and on-site Hubbard interaction terms are indicated schematically. At the end of the SKQD algorithm circuit measurements are made in the computational basis.}
    \label{fig:quantumcircuit}
\end{figure}

\textit{ii) Trotterization.} In SKQD, the quantum processor is responsible for time evolving the initial state $\left| \psi_0\right\rangle$ according to Eq.~\eqref{eq:time_evol} in order to produce the subspace $S_K$. Schematically, the Hamiltonian can be viewed as a sum of Pauli strings:
\begin{equation}
    H = P_1 + P_2 + \dots
\end{equation}
In practice, $H$ will contain many Pauli strings, but let us for simplicity concentrate on just two, namely  \(P_1\) and \(P_2\). The corresponding time-evolution operator can be expanded using the Zassenhaus formula,
\begin{equation}
    e^{-i(P_1+P_2)t}=e^{-iP_1t}e^{-iP_2t} e^{-\frac{t^2}{2}\left[ P_1,P_2\right]}\dots
\end{equation}
where the commutator $\left[ P_1,P_2\right]$ and higher-order nested commutators are generally nonzero. To account for the noncommutative Pauli strings, one can instead use the Lie-Trotter product formula\cite{trotter1959, suzuki1985decomposition}
\begin{equation}
    e^{A+B} = \lim_{n \to \infty}(e^Ae^B)^n,
\end{equation}
which holds also for $\left[A,B\right]\neq 0$. One can thus approximate the time-evolution operator to first order as\cite{trotter1959}
\begin{equation}
    e^{-iHt} = \left(e^{-iP_1\frac{t}{N}}e^{-iP_2\frac{t}{N}}\right)^N+\mathcal{O}\left(\frac{t^2}{N}\right),\label{eq:lietrotter:evolution}
\end{equation}
for finite $N$, or to second order as\cite{suzuki1985decomposition}
\begin{equation}
    e^{-iHt} = \left(e^{-iP_1\frac{t}{2N}}e^{-iP_2\frac{t}{N}}e^{-iP_1\frac{t}{2N}}\right)^N+\mathcal{O}\left(\frac{t^3}{N^2}\right).\label{eq:suzukitrotter:evolution}
\end{equation}

The approximations to the time-evolution operator given by Equations~\eqref{eq:lietrotter:evolution} and \eqref{eq:suzukitrotter:evolution} are known as the Lie-Trotter and Suzuki-Trotter decompositions, respectively. Both decompositions are available in the Qiskit SDK. We use the Suzuki-Trotter approximation for all time evolution circuits presented in this work. There is a tradeoff to be made as increasing the number of Trotter steps $N$ improves the accuracy but also increases the circuit depth, which is a limited resource on NISQ devices. In this work we use only $N=3$ and a heuristic value of $t=0.2$ for the majority of the calculations; see also Appendix~\ref{app:time}. (We note that real-time quantum simulation problems tend to be much more sensitive to the approximation error than the construction of the Krylov space $S_K$.) A representation of the time-evolution circuit for a short chain is given in Fig.~\ref{fig:quantumcircuit}.

\textit{iii) Sampling}. 
In principle, it is possible to obtain the Krylov space~\eqref{eq:krylovspace} without sampling and define a generalized eigenvalue problem in this $K\times K$-dimensional space. This is done in the related Krylov quantum diagonalization (KQD) algorithm\cite{Yoshioka2025}, which however requires many off-diagonal measurements and can produce a numerically ill-conditioned classical diagonalization problem. In SKQD\cite{yu2025skqd}, all states are measured in the computational basis and one obtains a standard eigenvalue problem. The tradeoff is that many bitstrings get sampled and used to construct the set $B$ in Eq.~\eqref{eq:projectedsubspace}, leading to a generally larger classical diagonalization problem in SKQD than in KQD. As more bitstrings are accumulated, the approximate groundstate energy gradually approaches the exact value. In practice, one runs a quantum circuit with some number of shots and some maximal Krylov dimension, which implies an upper bound to the sampled bitstrings.

\textit{iv) Filtering}. In order to minimize $D_\mathrm{proj}$ while capturing the physically relevant bitstrings, we employ post-selection. Specifically, we use a classical filtering routine that imposes two symmetry-informed conditions a bitstring must pass in order to be included in the projected space. We ensure i) that the Hamming weight is conserved, or in a physical sense, that the total number of electrons is conserved, and ii) that the total spin of the system is conserved.

We have implemented this workflow in Qiskit \cite{qiskit2024} and have analyzed results using both the Aer simulator and IBM quantum processing units of the Heron and Nighthawk architectures. The specific backends used were ibm-kingston (Heron r2), ibm-boston (Heron r3), and ibm-phoenix (Nighthawk r2). Once the bitstrings are sampled and filtered, the Hamiltonian is projected onto the subspace and diagonalized using the Qiskit SDK SQD add-on \cite{qiskit-addon-sqd}. We benchmark the ground state energy per site calculated using SKQD against the classical Lanczos diagonalization method. We use the HPhi package to perform the classical calculations \cite{Kawamura2017, Ido2024}.

\section{Results}\label{sec:results}

\begin{figure*}[htbp]
    \centering
    \includegraphics[width=\textwidth]{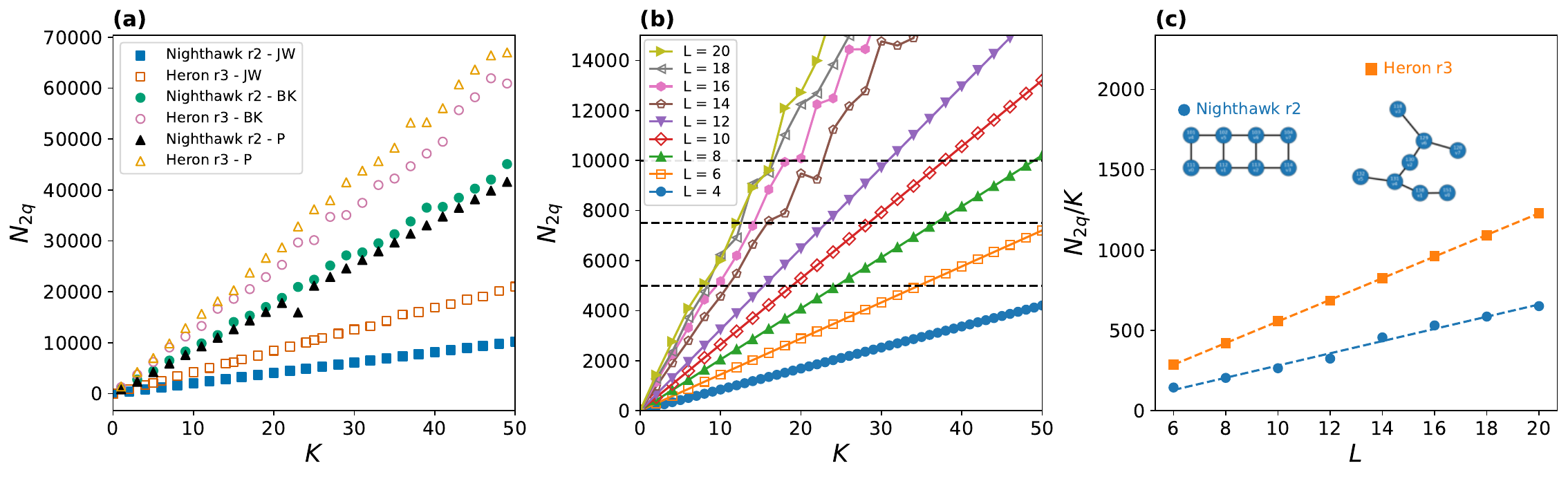}
    \caption{Linear scaling of the two-qubit gate count $N_{2q}$. 
    \textbf{(a)} Comparison of the Jordan-Wigner (JW), Bravyi-Kitaev (BK), and parity (P) mapping procedures for the Nighthawk r2 and Heron r3 platforms and for different Krylov dimensions $K$. All data are obtained for $L=8$.
    \textbf{(b)} System-size dependence for the JW mapping on the Nighthawk r2 processor. Dashed lines indicate rule-of-thumb maximal reliable $N_{2q}$ values for different generations of IBM hardware\cite{ibm_ftqc_2025}. 
    \textbf{(c)} Linear fits of the JW data in \textbf{(b)} reveals that the required two-qubit gate count per Krylov dimension scales linearly with the number of lattice sites.
    }
    \label{fig:figure2}
\end{figure*}

We first investigate the scaling of the two-qubit gate count $N_{2q}$ of transpiled circuits. Fig.~\ref{fig:figure2}(a) compares the three mapping protocols discussed in Sec.~\ref{sec:model}i). The number of two-qubit gates used by the circuits, $N_{2q}$, grows linearly with Krylov dimension $K$ for $L=8$, as can be expected since each Krylov step corresponds to acting with the same time-evolution operator. Such linear scaling has also been reported in spin systems \cite{yu2025skqd, brooks2026skqd} and lattice gauge theories \cite{rosanowski2025skqd}. We find that the JW mapping performs the best for our one-dimensional problem, and thus adopt it for the remainder of this work. We also find that the IBM Nighthawk r2 architecture shows more favorable scaling than Heron r3. This is likely due to their different topologies [shown in the insets of Fig.~\ref{fig:figure2}(c) for the $L=4$ Hubbard chain]: Heron uses a heavy hex lattice while Nighthawk uses a square lattice, which has a higher connectivity more naturally suited to Hubbard models.

Fig.~\ref{fig:figure2}(b) shows that $N_{2q}$ scales linearly with $K$ across a range of system sizes $L$, with slopes that depend on $L$. As shown in Fig.~\ref{fig:figure2}(c), the $N_{2q}$ data can be fitted to
\begin{equation}
    N_{2q}(K,L) = (aL-b)K,
\label{eq:n2q_fits}
\end{equation}
with $a=38$, $b=99.4$ for the Nighthawk r2 processor, and $a=67.33$, $b=117.9$ for the Heron r3 processor. Thus the two-qubit gate count per Krylov dimension scales linearly also with the system size. This has direct implications on practically reachable system sizes on NISQ hardware as indicated by the dashed lines in Fig.~\ref{fig:figure2}(b).

\begin{figure*}[htbp]
    \centering
    \includegraphics[width=\textwidth]{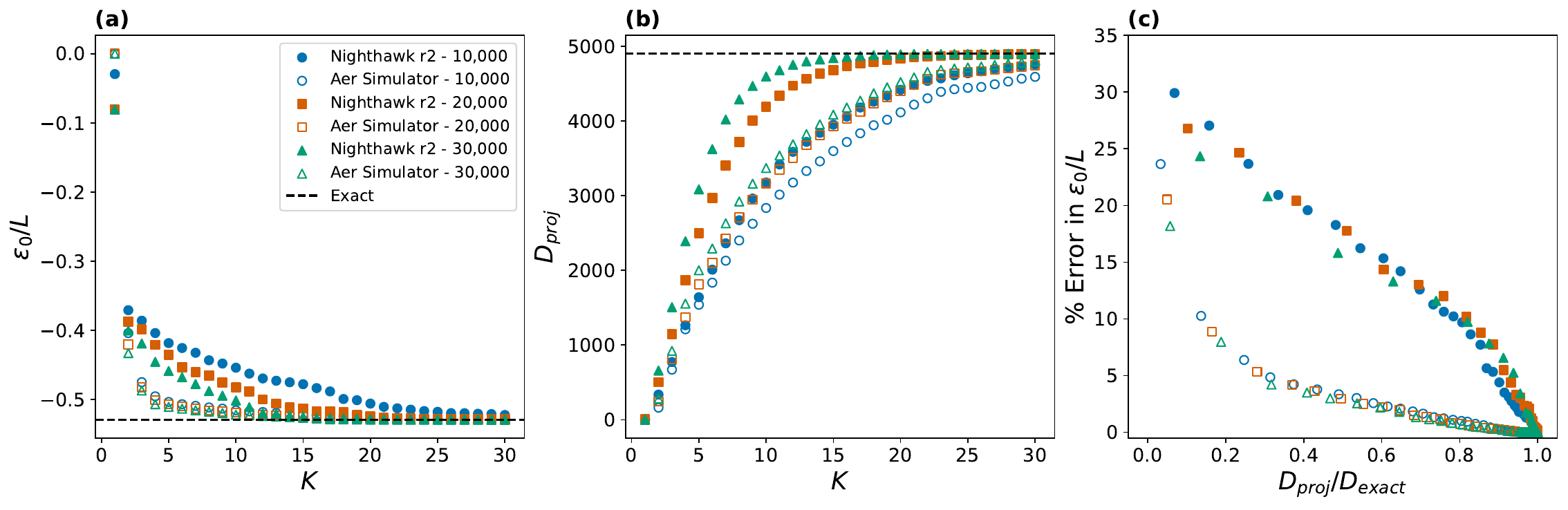}
    \caption{\raggedright Comparison between calculations using the Nighthawk r2 processor and the Aer Simulator using three different shot values for the $L=8$ system. \textbf{(a)} Convergence of the ground state energy per site \(\epsilon_0/L\) as a function of the Krylov dimension.
    \textbf{(b)} Growth of the projected Hilbert space dimension as the Krylov dimension increases.
    \textbf{(c)} The relative error in the approximated ground state energy compared to the exact value as a function of the ratio of the projected Hilbert space dimension and the full Hilbert space dimension used in the exact Lanczos calculation. When $D_\mathrm{proj}/D_\mathrm{exact}=1$ the classical diagonalization step in SKQD reproduces the full Lanczos diagonalization and yields the numerically exact ground state energy.
    } 
    \label{fig:figure3}
\end{figure*}

Fig.~\ref{fig:figure3} compares the performance of SKQD in a noiseless environment, using the Aer Simulator, with the performance in the presence of actual hardware noise, using the Nighthawk r2 processor. Fig.~\ref{fig:figure3} (a) demonstrates that both noiseless and noisy calculations for $L=8$ converge to the exact ground state energy obtained by Lanczos diagonalization for sufficiently high Krylov dimension. The noiseless results converge towards the exact energy more quickly than the hardware results, but are less impacted by the number of shots. However, the projected Hilbert space dimension $D_\mathrm{proj}$ grows faster with $K$ using hardware than simulators; see Fig.~\ref{fig:figure3}(b). $D_\mathrm{proj}$ grows as $K$ is increased until $D_\mathrm{proj}=D_\mathrm{exact}$, at which point the full relevant Hilbert space is sampled and the exact ground state energy should be reproduced. Indeed, we find a relative error on the order of $10^{-11}$ in this limit.

Fig.~\ref{fig:figure3}(c) shows the relative error as a function of the ratio of projected and full Hilbert space dimensions. This reveals a substantial impact of the noise. In a noiseless environment the ground state energy can be reasonably approximated using only a fraction of the exact Hilbert space. For example, we achieve a \(3\%\) error using roughly \(50\%\) of the entire Hilbert space. However, when quantum hardware are used for the bitstring sampling we only achieve a \(17\%\) error when diagonalizing a Hamiltonian with the same dimension. We call this difference in relative errors at the same value of $D_\mathrm{proj}/D_\mathrm{exact}$ the \emph{hardware gap}. The hardware gap is roughly $14$ ($16$) percentage points when $50\%$ ($30\%$) of the full Hilbert space has been sampled, indicating that sampling in a noiseless environment is substantially more efficient at obtaining the most relevant bitstrings. It is important to note that while increasing the shot count improves the convergence at a given Krylov dimension (this holds also for quantum spin systems\cite{brooks2026skqd}), it does not significantly affect the convergence as \(D_\mathrm{proj}\) increases.

\begin{figure}[htbp]
    \centering
    \includegraphics[width=1\linewidth]{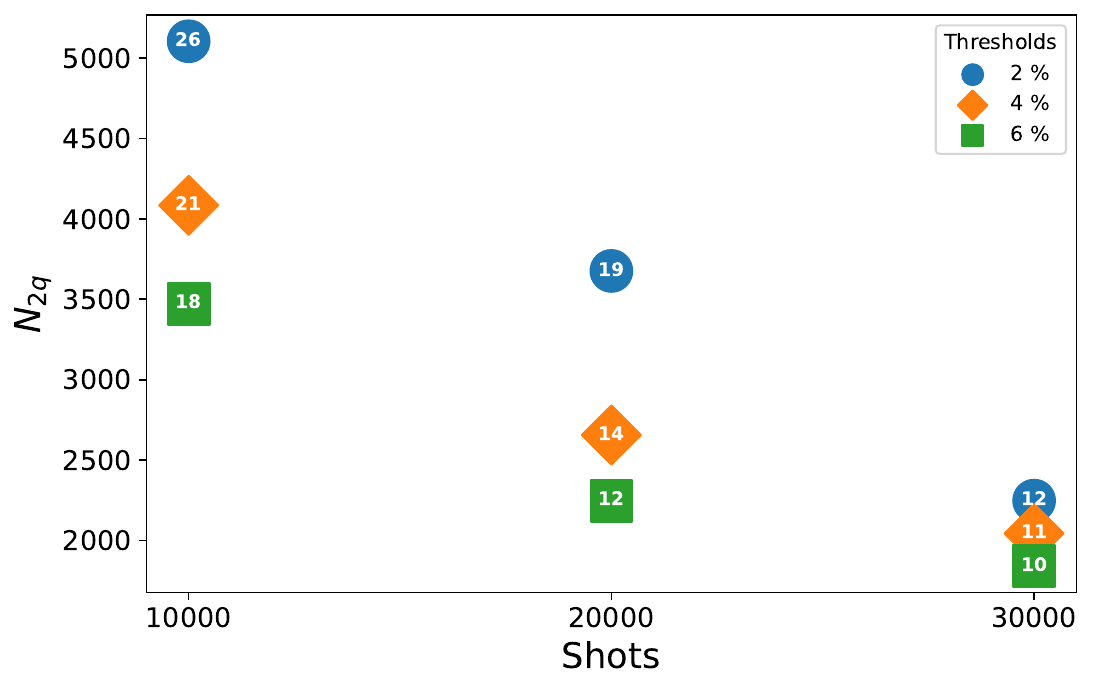}
    \raggedright
    \caption{\raggedright The role of the shot count. A given threshold for the acceptable relative error in the ground state energy can be reached at lower Krylov dimension (numbers inside the data points) and thus lower two-qubit gate counts if the shot count is increased. All data are obtained for $L=8$ using the Nighthawk r2 processor.
    }
    \label{fig:shotestimation}
\end{figure}

As Fig.~\ref{fig:figure3}(a) indicates, the convergence on hardware can be improved by raising either the Krylov dimension or the number of shots. Increasing the number of shots increases the chance of sampling low-probability bitstrings at a lower Krylov dimension, corresponding to quantum circuits with lower two-qubit gate counts. Accordingly, a given tolerable relative error in the ground state energy can be reached using more shallow circuits.  This trend is shown in Fig. ~\ref{fig:shotestimation}. However, this offers no guarantee that the dimension of the sampled subspace is significantly smaller than that of the full Hilbert space---cf. Fig.~\ref{fig:figure3}(b).

\begin{figure*}[htbp]
    \centering
    \includegraphics[width=\textwidth]{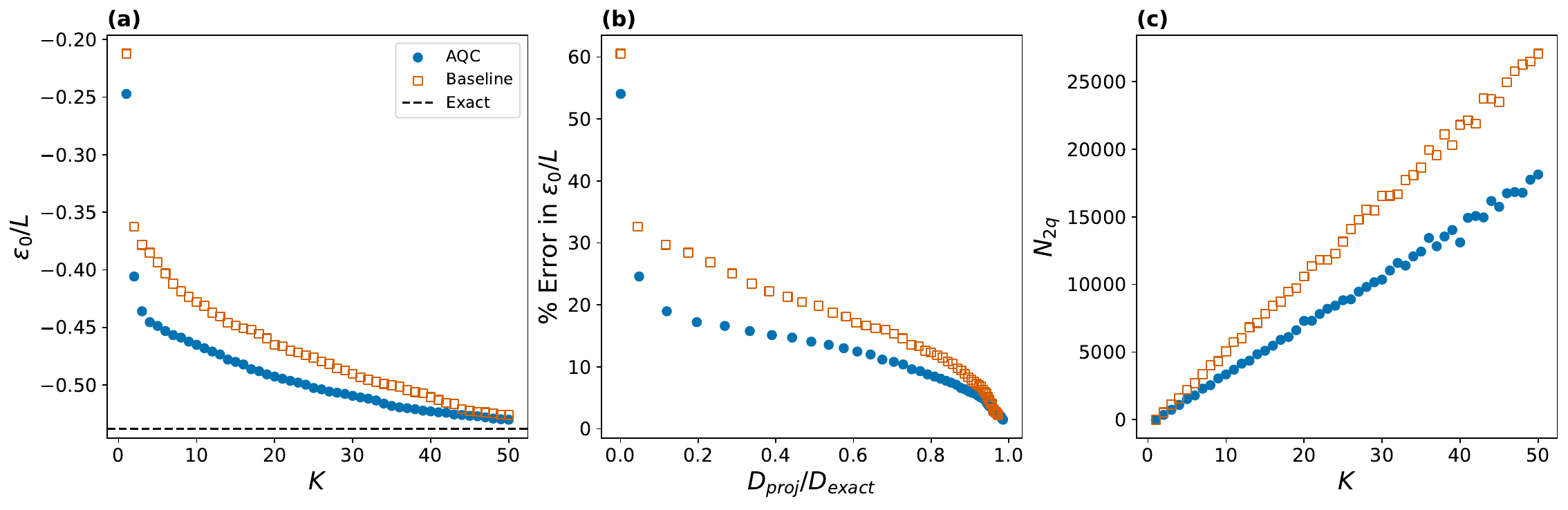}
    \caption{\raggedright Comparison of SKQD with and without AQC-compressed circuits on the ibm-kingston backend for a system of $L=10$ ($20$ qubits) using $100{,}000$ shots. \textbf{(a)} Convergence to the exact ground state energy as a function of Krylov dimension $K$. AQC improves on the baseline at each value of $K$, however the differences diminish at large $K$. \textbf{(b)} The relative error also converges more quickly using AQC as the projected Hilbert space dimension approaches the full dimension. \textbf{(c)} The two-qubit count using AQC-compressed circuits is also linear as a function of $K$, but with a lower slope than baseline circuits.
    }    
    \label{fig:aqc_advantage}
\end{figure*}

Since each two-qubit gate operation contributes to the accumulated hardware noise effects, we next investigate whether using AQC compression of the time-evolution operator $U=e^{i\hat{H}t}$ can help improve the convergence. If AQC is effective at reducing the two-qubit gate count $N_{2q}$, it could also allow handling larger system sizes. To highlight the impact of AQC, we use the Heron r2 processor, which generically requires higher $N_{2q}$ values than Nighthawk r2 and has a larger two-qubit gate error rate than Heron r3. Due to the reduced two-qubit gate count shown in Fig.~\ref{fig:aqc_advantage}(c), we observe quicker convergence towards the ground state energy as the Krylov space dimension $K$ is increased [Fig.~\ref{fig:aqc_advantage}(a)]. Using AQC we recover $98.54\%$ of the ground state energy compared to only $97.77\%$ without compressing the circuits. The relative error is also lower at the same $D_\mathrm{proj}/D_\mathrm{exact}$ ratio as shown in Fig.~\ref{fig:aqc_advantage}(b). Fig.~\ref{fig:aqc_advantage}(c) indicates that AQC will be particularly beneficial for system sizes requiring higher Krylov dimensions. For $L=10$ we find a compression ratio of $66.27\%$. Using AQC-SKQD reduced the quantum processor time for the full calculation in Fig.~\ref{fig:aqc_advantage}(c) (i.e. for all values of $K$) by approximately $23\%$ compared to the baseline SKQD calculation.

\section{Discussion}\label{sec:discussion}

Our findings indicate that the application of SKQD to strongly correlated electron systems faces distinct near-term and long-term challenges. The algorithm is currently limited by the number of two-qubit gate operations that can reliably be executed. In a noiseless environment, it is possible to quickly recover the bitstrings that contribute the most to the ground state energy. However, on NISQ hardware, the subspace accumulates many less relevant bitstrings that hardly contribute to the ground state energy; see Fig.~\ref{fig:figure3}(c). Circuit compression methods such as AQC can reduce the two-qubit gate count and thereby improve the convergence on quantum processors as shown in Fig.~\ref{fig:aqc_advantage}. It would also be interesting to consider variational improvements on the Suzuki-Trotter decomposition\cite{AssiVogl2026} in future work. Hardware improvements should also improve the overall performance of SKQD over time.

We identified a hardware gap [Fig.~\ref{fig:figure3}(c)] between the convergence rate towards the exact ground state on current quantum hardware compared to noiseless simulators. We have demonstrated that a reduction in circuit depth via AQC can improve this convergence. Future work may investigate other potential factors, such as readout errors and decoherence times. The goal prior to large-scale fault-tolerant quantum computers should be to apply error mitigation techniques that reduce such errors and study the factors contributing to the hardware gap. The hardware gap may also be affected by algorithm parameters. We have shown that although increasing the number of shots improves convergence over the Krylov dimension, it does not affect the convergence as the Hamiltonian subspace grows. 
Future work can investigate the impact of evolution time (see Appendix~\ref{app:time}) and number of Trotter steps, as well as the choice of sampling basis. We note that recent state vector simulations on the half-filled Fermi-Hubbard ladder show promising accuracy and classical resource reduction using the momentum basis \cite{leicester2026skqd}.

\begin{figure}[htbp]
    \centering
    \includegraphics[width=1\linewidth]{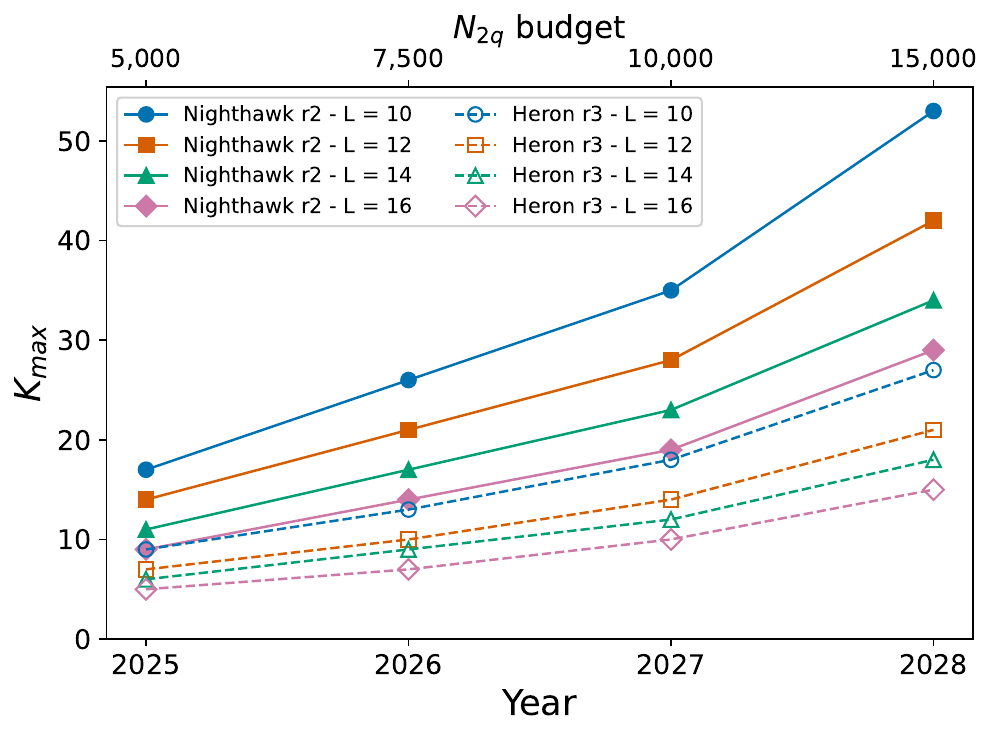}
    \raggedright
    \caption{\raggedright Projected reachable maximal Krylov dimensions as a function of year (bottom axis) and two-qubit gate count budget (top axis). The future projections are based on our fits to Eq.~\eqref{eq:n2q_fits}, and on the number of reliable two-qubit gate operations before noise becomes an important factor estimated in IBM's roadmap for upcoming hardware \cite{ibm_ftqc_2025}. (Note that the Heron architecture is not expected to improve beyond the 2025 value; the associated projected values serve as more conservative scalings for the Nighthawk architecture.)}
    \label{fig:kmax_extrapolation}
\end{figure}

\begin{figure}[htbp]
    \centering
    \includegraphics[width=1\linewidth]{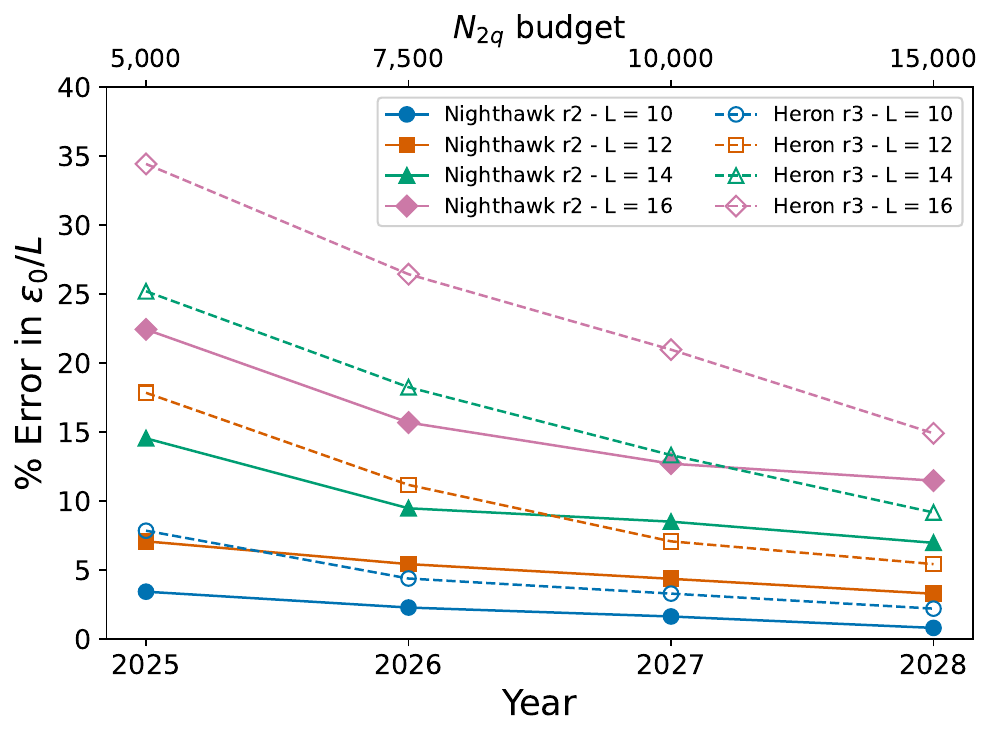}
    \raggedright
    \caption{\raggedright Projected reachable relative error in the ground state energy as a function of year (bottom axis) and two-qubit gate count budget (top axis). The future projections are based on our forecast values of the maximal reachable Krylov dimension $K_\mathrm{max}$ [Fig. ~\ref{fig:kmax_extrapolation}] and calculations using the theoretically proposed optimal evolution time of $t = \frac{\pi}{||H||}$ \cite{Kirby_2024, Epperly_2022} and a conservative shot value of $50{,}000$. (Note that the Heron architecture is not expected to improve beyond the 2025 value; the associated projected values serve as more conservative scalings for the Nighthawk architecture.)
    }
    \label{fig:accuracy_extrapolation}
\end{figure}

IBM has released a roadmap for their planned hardware that includes predictions for the number of reliable two-qubit gate budgets reachable in a given year \cite{ibm_ftqc_2025}. While claims of future performance are not guarantees, it is interesting to use them to forecast the potential SKQD performance in coming years. We have therefore reproduced the predicted two-qubit gate budgets for a given year in the top axes of Figs.~\ref{fig:kmax_extrapolation} and \ref{fig:accuracy_extrapolation}. Based on the fits for Heron r3 and Nighthawk r2 to Eq.~\eqref{eq:n2q_fits}, we calculate the maximum Krylov dimension that will yield a two qubit gate count less than the recommended budget on the IBM Quantum Roadmap. We plot data points for both the Heron and Nighthawk architectures even though the Heron architecture is not expected to improve i) in order to highlight the effect of architectural improvements, and ii) since there is substantial uncertainty in such extrapolations. The extrapolations due to the Heron fits can thus serve as less optimistic projections. As shown in Fig.~\ref{fig:kmax_extrapolation}, a larger two-qubit gate budget is expected to make time-evolution circuits reaching higher Krylov dimensions more reliable. We then use the Aer Simulator to calculate the relative ground state error at this maximal reachable Krylov dimension; see Fig.~\ref{fig:accuracy_extrapolation} for the resulting projections. Extrapolations of either fit suggest that larger system sizes will come in reach of the method assuming approximate ground state energies are acceptable.

The long-term goal is fault-tolerant quantum computing. By 2029, IBM's roadmap\cite{ibm_ftqc_2025} predicts that their Starling processor will feature 200 logical qubits and be able to reliably perform 100 million two-qubit gate operations, which would be a remarkable improvement over the hardware used in this study. Similarly, Quantinuum predicts to release Apollo, a trapped-ion quantum computer with hundreds of qubits, by 2029 \cite{quantinuum_roadmap}. Their predicted logical error rate range $[10^{-5}-10^{-10}]$ suggests a range of possible two-qubit gate budgets comparable to IBM's Starling. If such predictions hold true, the SKQD algorithm should soon become able to sample the Hilbert space of very large systems.

If so, SKQD can promise a genuine quantum sampling advantage only for systems beyond the reach of Lanczos diagonalization (well above the $20-24$ sites noted in Sec.~\ref{sec:intro}) and outside the regimes where DMRG and QMC remain fully controlled. While we have focused here on half-filled one-dimensional one-band systems, weakly doped two-dimensional one- or multi-orbital Hubbard systems are of particular interest to the condensed matter physics community and highly challenging for classical computing. However, advantage also requires that the ground state is concentrated in a basis that the circuits can sample efficiently. This means that SKQD may be particularly suitable to less strongly correlated systems\cite{piccinelli2025sqdrift}. For the Hubbard model at strong coupling and half-filling, the doubly occupied states get suppressed so that the weight is mostly contained in $\binom{L}{L/2}$ singly occupied configurations, which still grows exponentially fast with system size. At weak coupling the state is compact in momentum space but spread in the real-space basis (cf.\ Ref.~\cite{leicester2026skqd}); intermediate coupling is likely the hardest for any single basis. We therefore regard the ratio of subspace size to sector dimension as the relevant scaling metric.

In our calculations we observed an issue when targeting the exact ground state energy. To obtain it, we had to sample the full Hilbert space, thereby observing the same classical bottleneck as in Lanczos diagonalization. In such cases, SKQD offers no direct advantage over conventional methods. However, there is a possibility that SKQD-sampling could help reduce the quantum resources required for eventual diagonalization on quantum hardware using, for example, QPE. The limitations of SKQD also switch to the classical side in long-term scenarios where large systems become accessible. One approach to control the growth of the classical diagonalization problem is to select a better classically prepared reference state, which should reduce the required Krylov dimension through a larger overlap with the ground state \cite{piccinelli2025sqdrift}, at the price of a deeper state preparation circuit. This is reminiscent of physics-informed initializations of simulations on classical computers, Randomized propagators such as SqDRIFT \cite{piccinelli2025sqdrift} and native fermionic gate sets as in ffsim \cite{Sung2026ffsimfaster} could further reduce circuit depth. Alternatively, related algorithms such as KQD\cite{Yoshioka2025} may become the standard after the emergence of fault-tolerant platforms.

\section{Conclusions}\label{sec:conclusions}
We have shown that the SKQD algorithm can approximate the ground state energy of the one-dimensional Fermi-Hubbard model while reducing the amount of classical resources required for the diagonalization process. Based on our results, we have identified a classical bottleneck for exact ground state energy calculations and propose that SKQD will need to be used in-tandem with another quantum algorithm to account for the exponential scaling of the relevant Hilbert space in such applications.

SKQD is, however, a viable option for approximate ground state energy calculations on on strongly correlated electron systems. The performance of the algorithm is projected to improve on upcoming NISQ hardware (Sec.~\ref{sec:discussion}). We have observed a gap in the relative error between state-vector simulator calculations and calculations on quantum hardware, which is proposed to be mainly caused by hardware noise. Approximate quantum circuits are shown to be a promising approach to compressing the evolution circuits, thereby reducing the required quantum resources and improving the convergence towards the ground state.

Reaching quantum utility with SKQD will require moving beyond the half-filled Hubbard chain to systems that are more challenging for, or outside the reach of, state-of-the-art quantum many-body methods on classical computers. Better reference states, randomized propagators and native fermionic gate sets are all promising routes to reduce the quantum resources further (Sec.~\ref{sec:discussion}), but their net benefit for lattice models remains to be tested. Along with projected hardware improvements it is a very exciting time for quantum computing and many-body theory. Perhaps the closest parallel in history is the emergence of electronic computers in the 20th century\cite{Sheldon1953,Brooker1953}.

\emph{Note added:} While preparing this manuscript, we became aware of a preprint \cite{leicester2026skqd} reporting complementary results on two-leg Fermi-Hubbard ladders.

\section*{Supplementary Material}
The supplementary material provides results for the two-qubit gate count scaling across multiple system sizes, and additional SKQD benchmarks using the Aer simulator and on the Nighthawk r2 and Heron r3 architectures for different system sizes.

\begin{acknowledgments}
We thank Meltem Tolunay and Nate Earnest-Noble for helpful discussions. We are grateful to the University of Missouri's Quantum Innovation
Center (MU QIC), College of Engineering, and College of Arts \& Science for supporting this research through two summer internships (A.C. 2025, and M.B. 2026). The quantum computation for this work was performed on the MU QIC, in partnership with IBM Quantum and facilitated by Research Support Services at the University of Missouri, Columbia, MO. DOI: 10.32469/10355/107781. Part of the classical computation for this work was performed on the high performance computing infrastructure operated by Research Support Solutions in the Division of IT at the University of Missouri, Columbia MO DOI: 10.32469/10355/97710
\end{acknowledgments}
% Acknowledgment citations according to
% https://engineering.missouri.edu/quantum-innovation-center/resources/
% https://itrss-wiki.rnet.missouri.edu/pub/hpc/hellbender#citation

\section*{Author Declarations}
\subsection*{Conflict of interest}
The authors have no conflicts to disclose.

\subsection*{Author Contributions}
% Following format at https://publishing.aip.org/resources/researchers/policies-and-ethics/authors/#Taxonomy
\textbf{Matthew Bruenning}: Conceptualization (supporting); Data Curation (lead); Formal Analysis (equal); Investigation (equal); Methodology (equal); Software (equal); Visualization (lead); Writing -- original draft (equal); Writing -- review \& editing (equal).\newline
\textbf{Amarnath Chakraborty}: Conceptualization (equal); Formal Analysis (equal); Investigation (equal); Methodology (equal); Software (equal); Writing -- original draft (supporting); Writing -- review \& editing (equal).\newline
\textbf{Pontus Laurell}: Conceptualization (equal); Formal Analysis (supporting); Methodology (equal); Project Administration (lead); Supervision (lead); Writing -- original draft (equal); Writing -- review \& editing (equal).

\section*{Data Availability Statement}
The data that support the findings of this study are openly available in Zenodo at \url{https://doi.org/10.5281/zenodo.24665600}. The software used in this study is openly available at \url{https://github.com/mbruenning/SKQD_FermiHubbard}.

\appendix
\section{Evolution time analysis}\label{app:time}
\begin{figure*}[htbp]
    \centering
    \includegraphics[width=\textwidth]{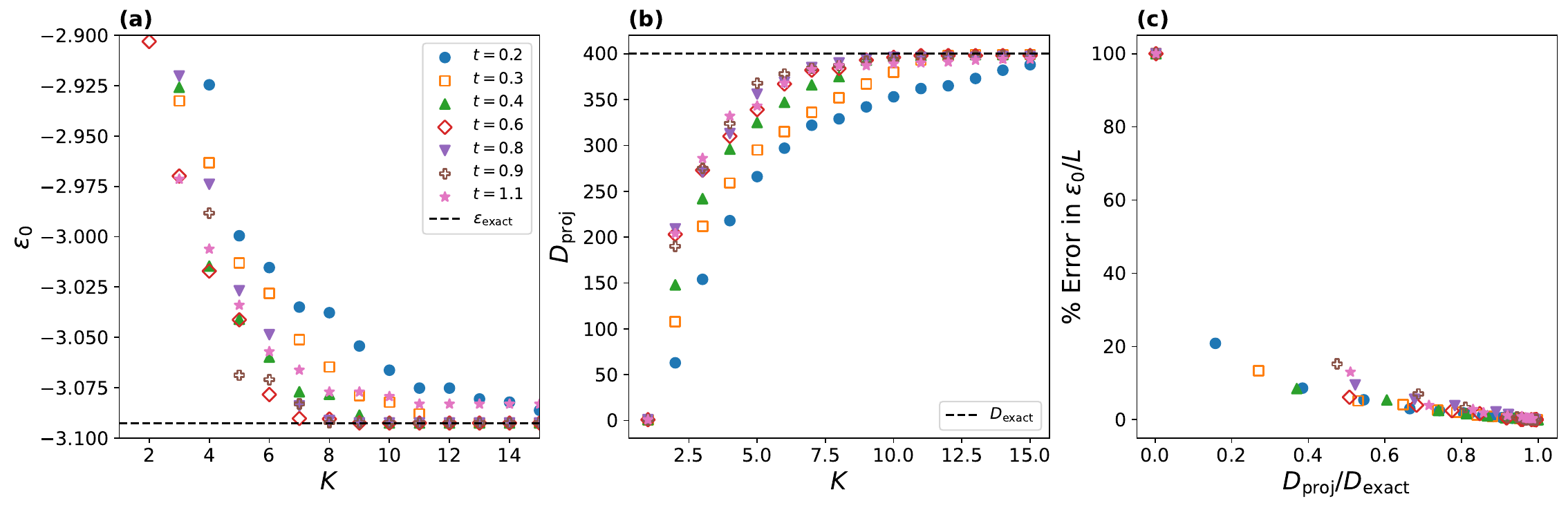}
    \caption{SKQD calculations using various evolution times for the $L=6$ lattice chain using the Aer Simulator.}
    \label{fig:evolutiontime}
\end{figure*}

Fig.~\ref{fig:evolutiontime} shows the impact of the evolution time on SKQD calculations using state-vector simulations and a system size of $L=6$ and a fixed number of Trotter steps $N=3$. As panel (a) shows, raising the evolution time can improve the convergence towards the exact ground state at fixed Krylov dimension $K$, due to more rapidly sampling more bitstrings [panel (b)]. However, there does not appear to be any significant impact on the relative error at a given ratio between the dimension of the projected and full Hilbert spaces; see Fig.~\ref{fig:evolutiontime}(c).

\section*{References}
\bibliography{QC.bib}
\end{document}

\title{Supplementary Material for ``Benchmarking sample-based Krylov quantum diagonalization for Hubbard models on near-term superconducting quantum computers''}

\author{Matthew Bruenning}
%\thanks{These authors contributed equally to this work.}
\affiliation{Department of Physics and Astronomy, University of Missouri, Columbia, Missouri 65211, USA}
%\affiliation{MU Quantum Innovation Center, University of Missouri, Columbia, Missouri 65211, USA}

\author{Amarnath Chakraborty}
%\thanks{These authors contributed equally to this work.}
\affiliation{Department of Physics and Astronomy, University of Missouri, Columbia, Missouri 65211, USA}
%\affiliation{MU Quantum Innovation Center, University of Missouri, Columbia, Missouri 65211, USA}
\affiliation{Center for Theoretical Physics (CTP), Seoul National University, Seoul 08826, Korea}

\author{Pontus Laurell}
%\email{plaurell@missouri.edu}
\affiliation{Department of Physics and Astronomy, University of Missouri, Columbia, Missouri 65211, USA}
%\affiliation{MU Quantum Innovation Center, University of Missouri, Columbia, Missouri 65211, USA}
\affiliation{Materials Science and Engineering Institute, University of Missouri, Columbia, Missouri 65211, USA}

\date{\today}
\maketitle

\section*{Additional two qubit gate count scaling}
\begin{figure*}[htbp]
    \centering
    \begin{subfigure}[t]{0.32\linewidth}
        \centering
        \includegraphics[width=\linewidth]{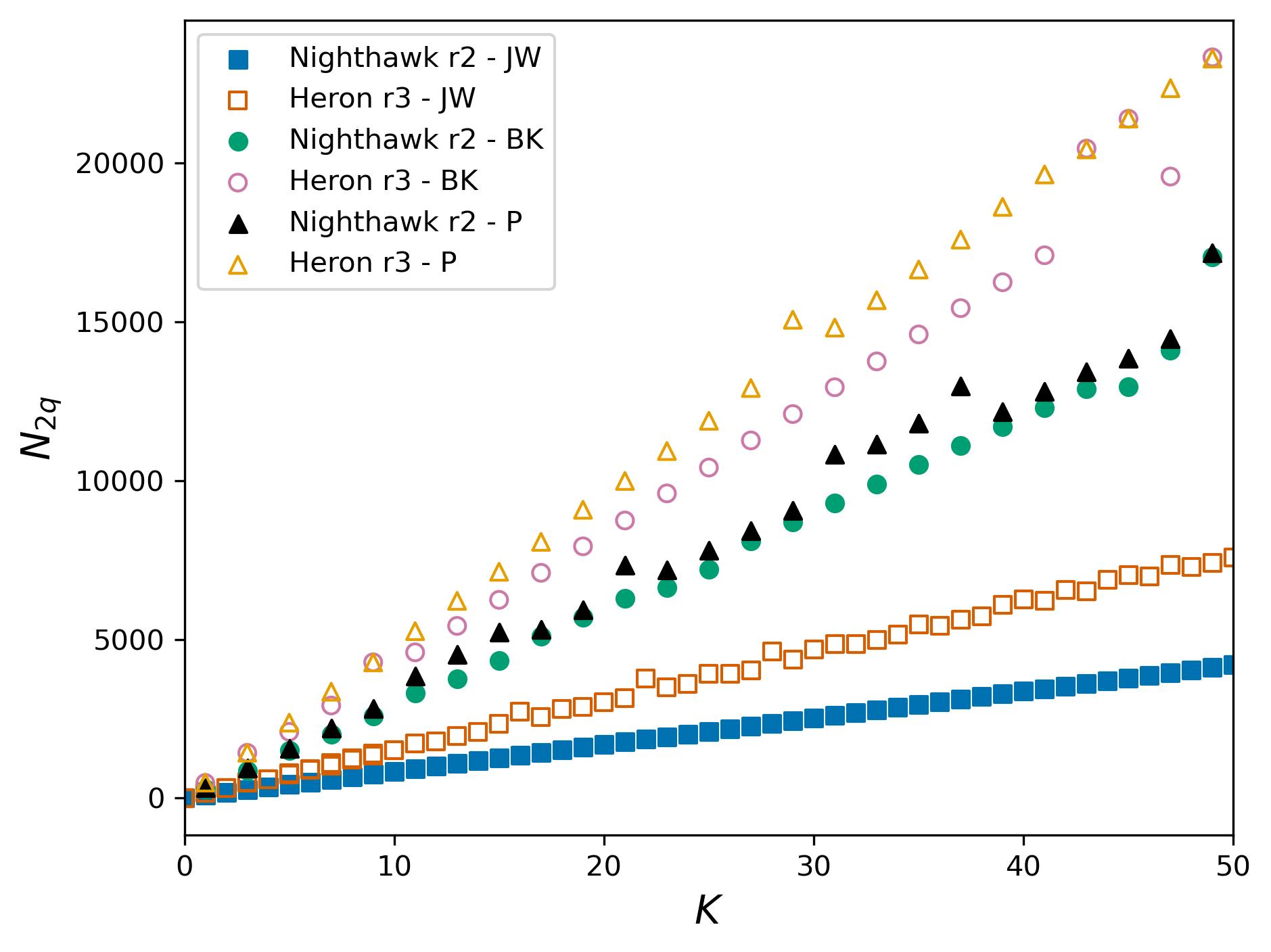}
        \caption{$L=4$}
        \label{fig:mapping_metrics_4site}
    \end{subfigure}\hfill
    \begin{subfigure}[t]{0.32\linewidth}
        \centering
        \includegraphics[width=\linewidth]{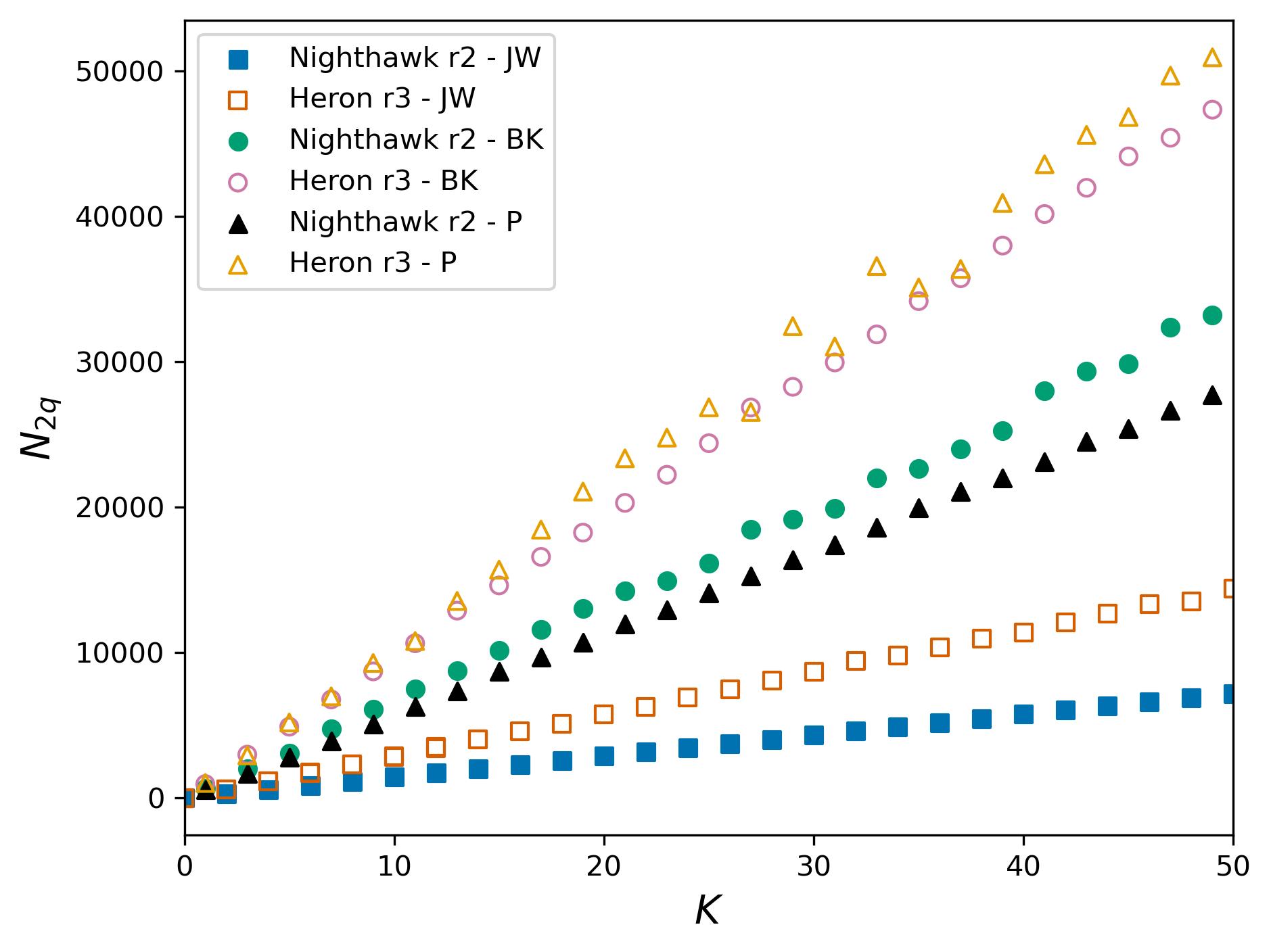}
        \caption{$L=6$}
        \label{fig:mapping_metrics_6site}
    \end{subfigure}\hfill
    \begin{subfigure}[t]{0.32\linewidth}
        \centering
        \includegraphics[width=\linewidth]{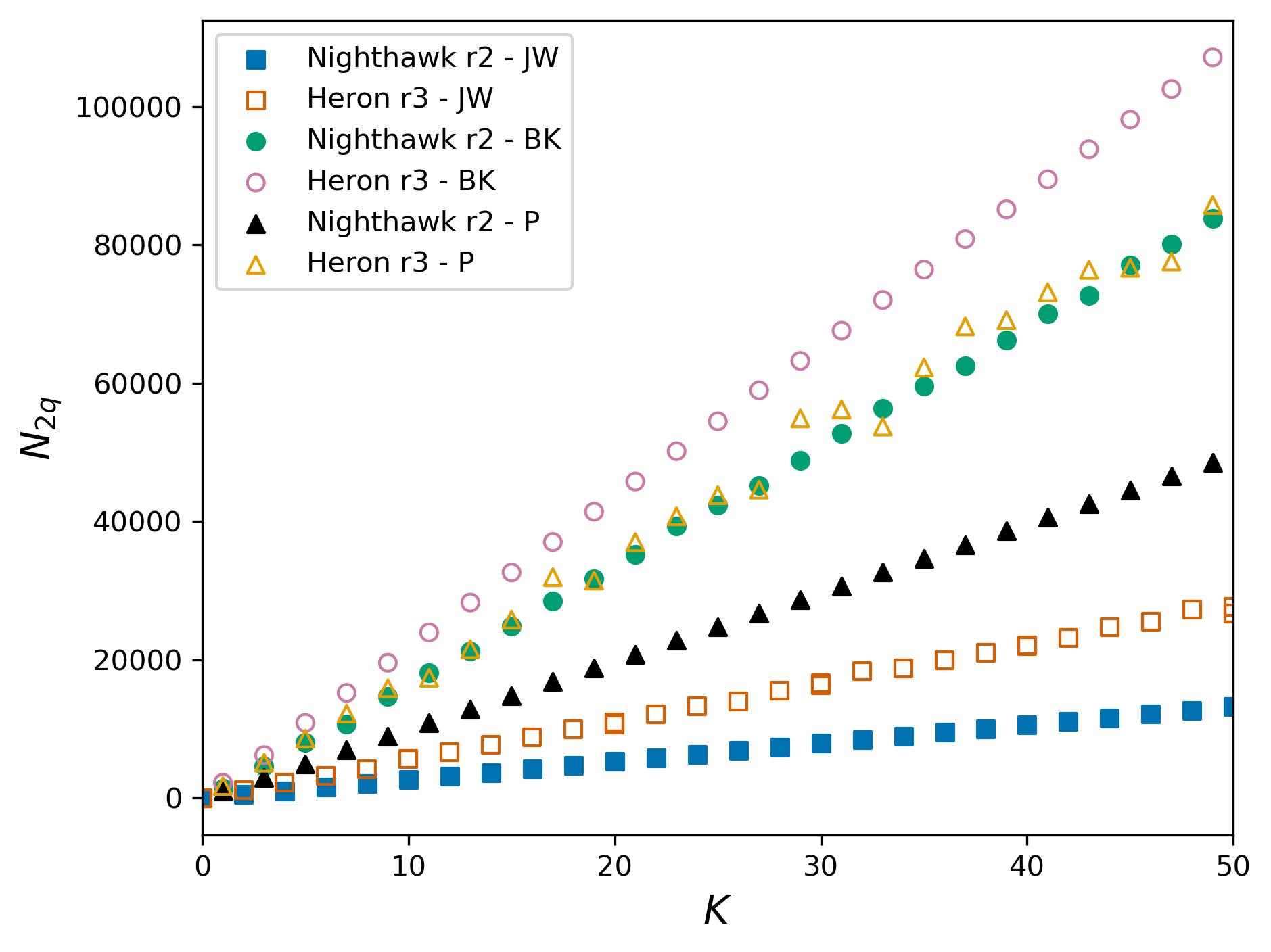}
        \caption{$L=10$}
        \label{fig:mapping_metrics_10site}
    \end{subfigure}

    \vspace{0.5em}

    \begin{subfigure}[t]{0.32\linewidth}
        \centering
        \includegraphics[width=\linewidth]{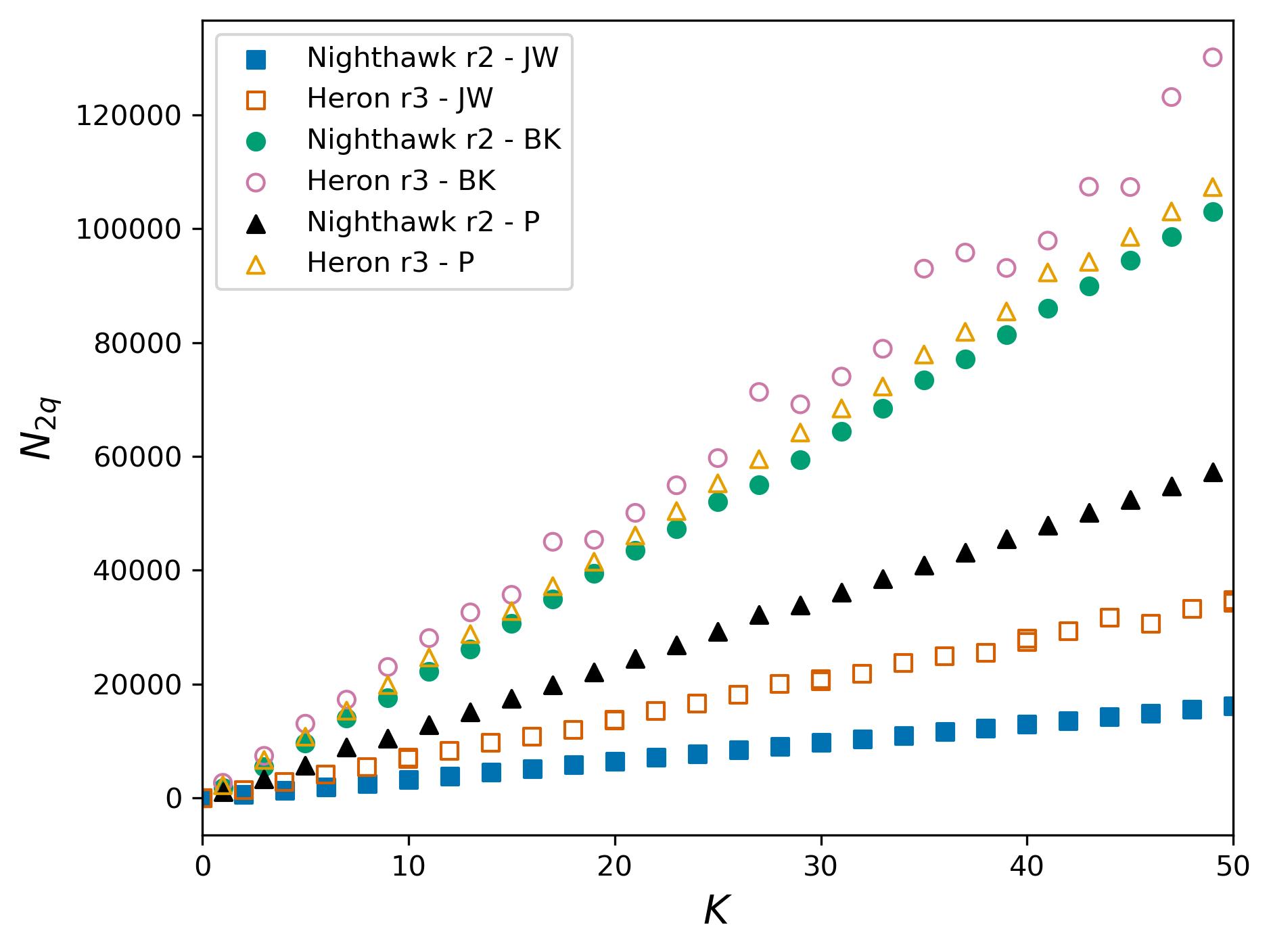}
        \caption{$L=12$}
        \label{fig:mapping_metrics_12site}
    \end{subfigure}\hfill
    \begin{subfigure}[t]{0.32\linewidth}
        \centering
        \includegraphics[width=\linewidth]{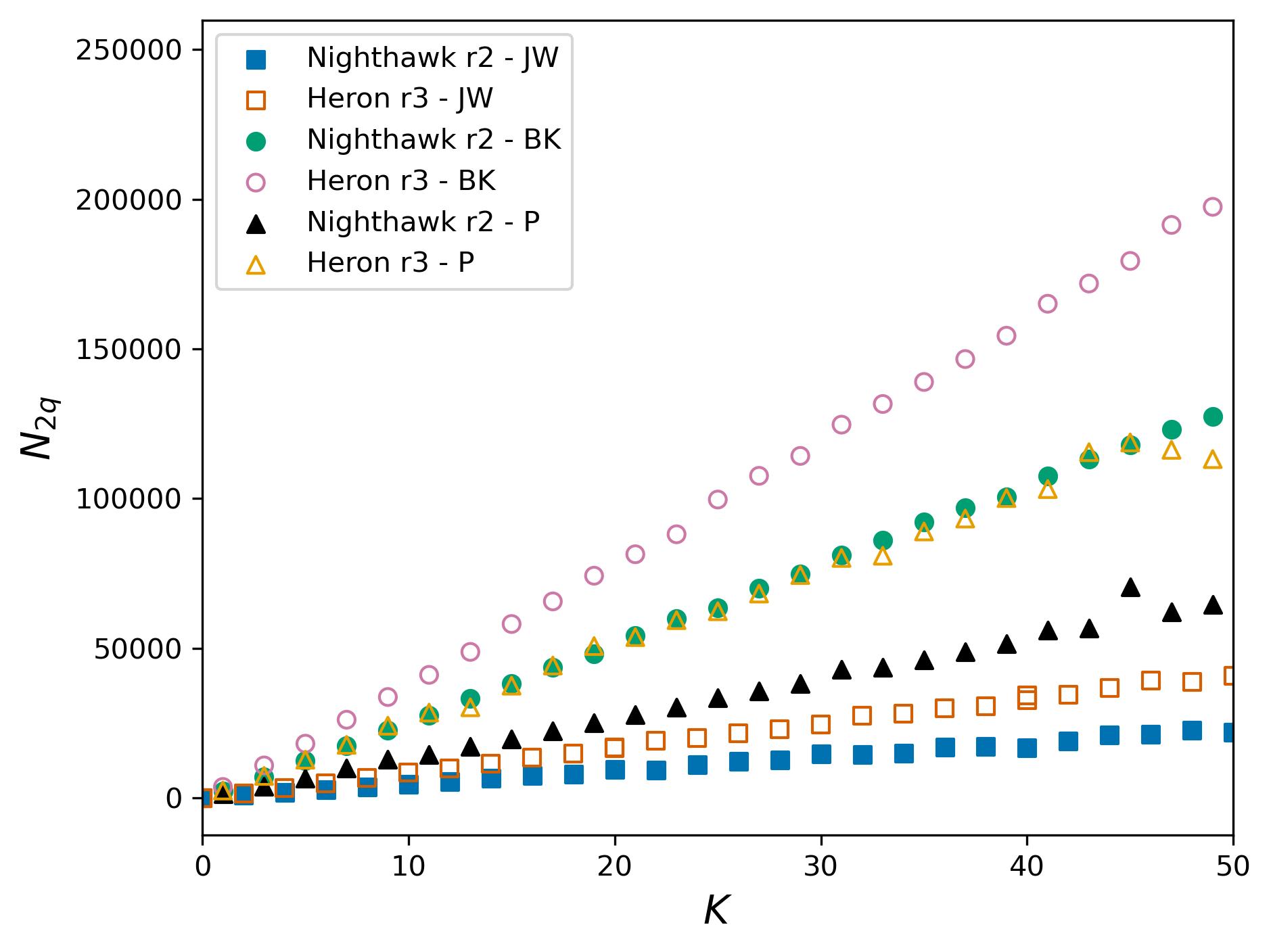}
        \caption{$L=14$}
        \label{fig:mapping_metrics_14site}
    \end{subfigure}\hfill
    \begin{subfigure}[t]{0.32\linewidth}
        \centering
        \includegraphics[width=\linewidth]{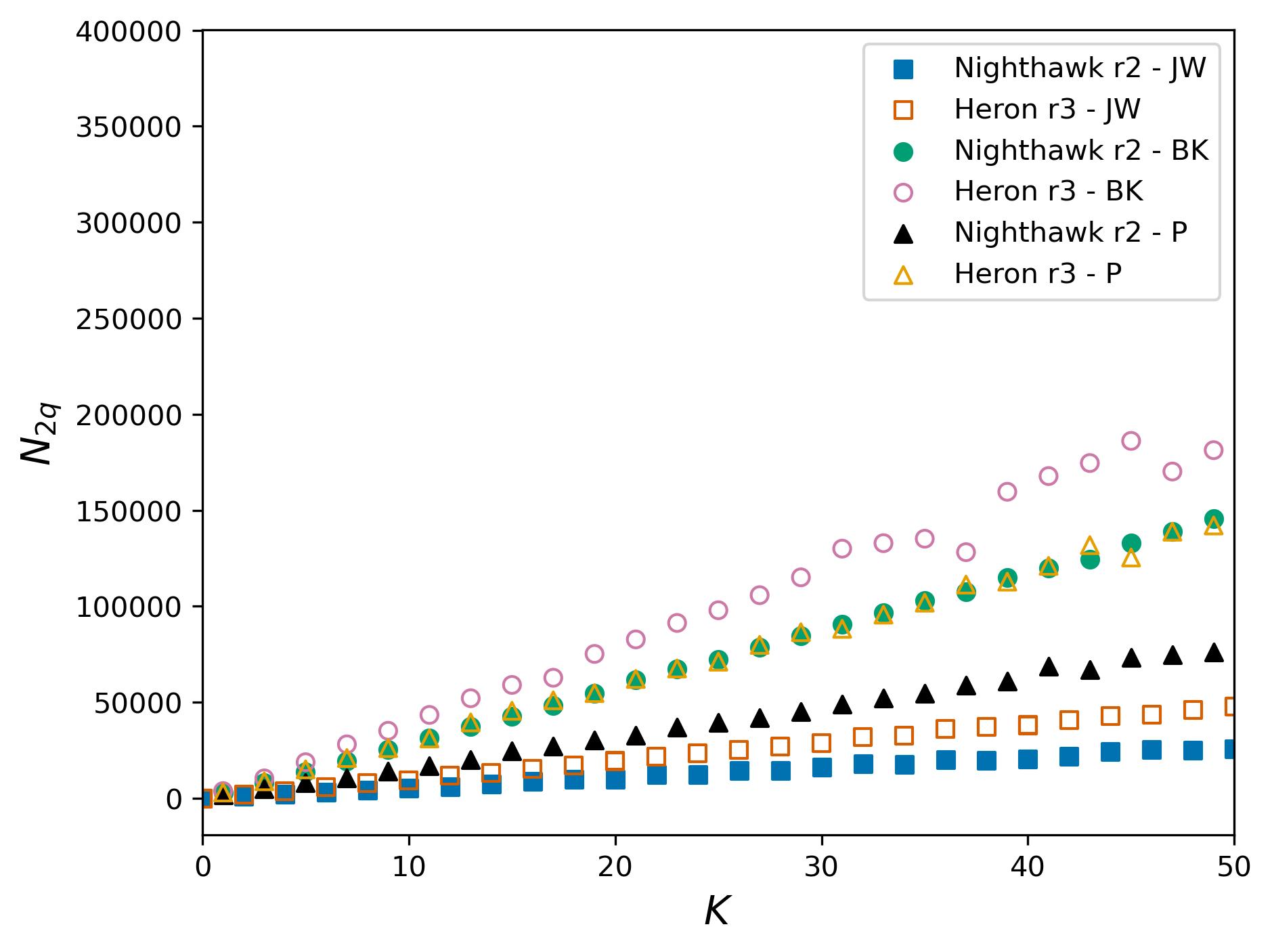}
        \caption{$L=16$}
        \label{fig:mapping_metrics_16site}
    \end{subfigure}

    \raggedright
    \caption{Linear scaling of the two-qubit gate count for lattice chains of length (a) $L=4$, (b) $L=6$, (c) $L=10$, (d) $L=12$, (e) $L=14$, and (f) $L=16$ for different mapping methods on different backends.}
    \label{fig:mapping_metrics_all}
\end{figure*}

Figure~\ref{fig:mapping_metrics_all} showcases the scaling of the two-qubit gate count $N_{2q}$ of transpiled circuits for different system sizes, mapping methods, and backends; cf. Fig.~2 in the main text. We observe approximately linear scaling for all cases observed.

\newpage
\section*{Additional SKQD calculations}
\begin{figure*}[htbp]
    \centering
    \includegraphics[width=\textwidth]{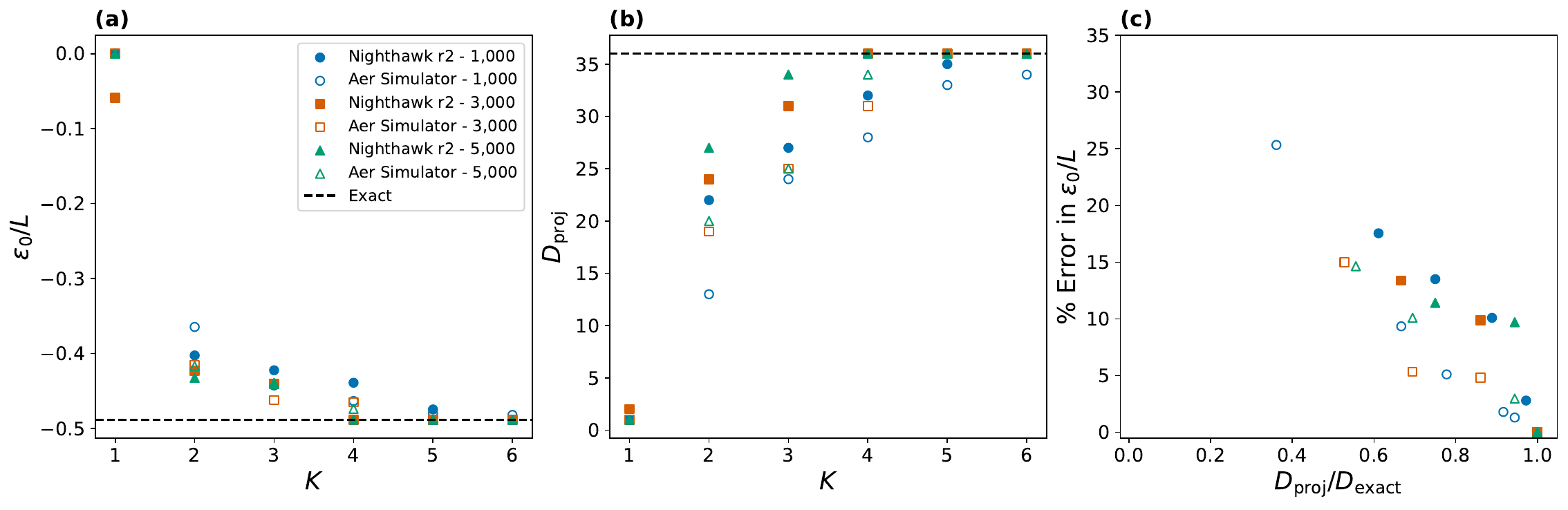}
    \caption{SKQD calculation for the $L=4$ lattice chain using Nighthawk r2 and the Aer Simulator.}
    \label{fig:4site_calc_nighthawk}
\end{figure*}

\begin{figure*}[htbp]
    \centering
    \includegraphics[width=\textwidth]{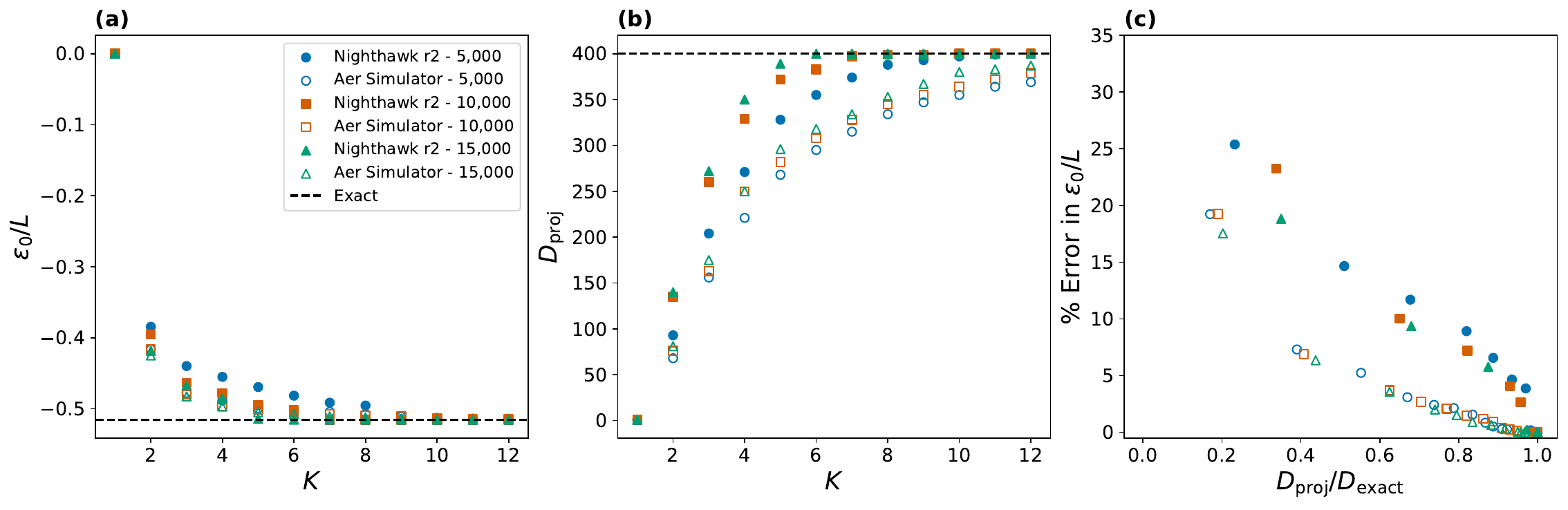}
    \caption{SKQD calculation for the $L=6$ lattice chain using Nighthawk r2 and the Aer Simulator.}
    \label{fig:6site_calc_nighthawk}
\end{figure*}

\begin{figure*}[htbp]
    \centering
    \includegraphics[width=\textwidth]{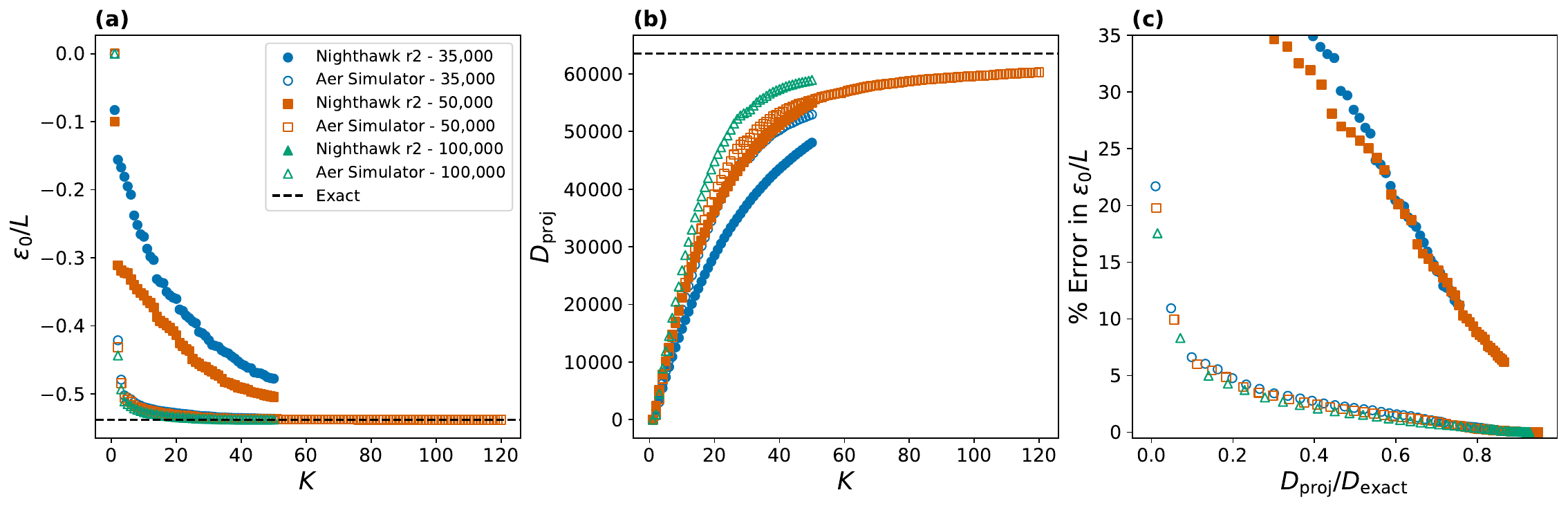}
    \caption{SKQD calculation for the $L=10$ lattice chain using Nighthawk r2 and the Aer Simulator.}
    \label{fig:10site_calc_nighthawk}
\end{figure*}

Figure~3 in the main text compares SKQD calculations using the Nighthawk r2 processor and the Aer Simulator using three different shot values for the $L=8$ system. We have completed similar calculations for different system sizes as shown in Fig.~\ref{fig:4site_calc_nighthawk} for $L=4$, Fig.~\ref{fig:6site_calc_nighthawk} for $L=6$, and Fig.~\ref{fig:10site_calc_nighthawk} for $L=10$. The $L=4$ results converge very quickly in the Krylov dimension $K$ and show a less pronounced hardware gap than is seen at larger system sizes. For $L=10$ we do not see full convergence when running on the Nighthawk r2 hardware before running out of the two-qubit gate count budget ($N_{2q,max}\approx 7,500$). AQC may help improve the on-hardware convergence further.

\begin{figure*}[htbp]
    \centering
    \includegraphics[width=\textwidth]{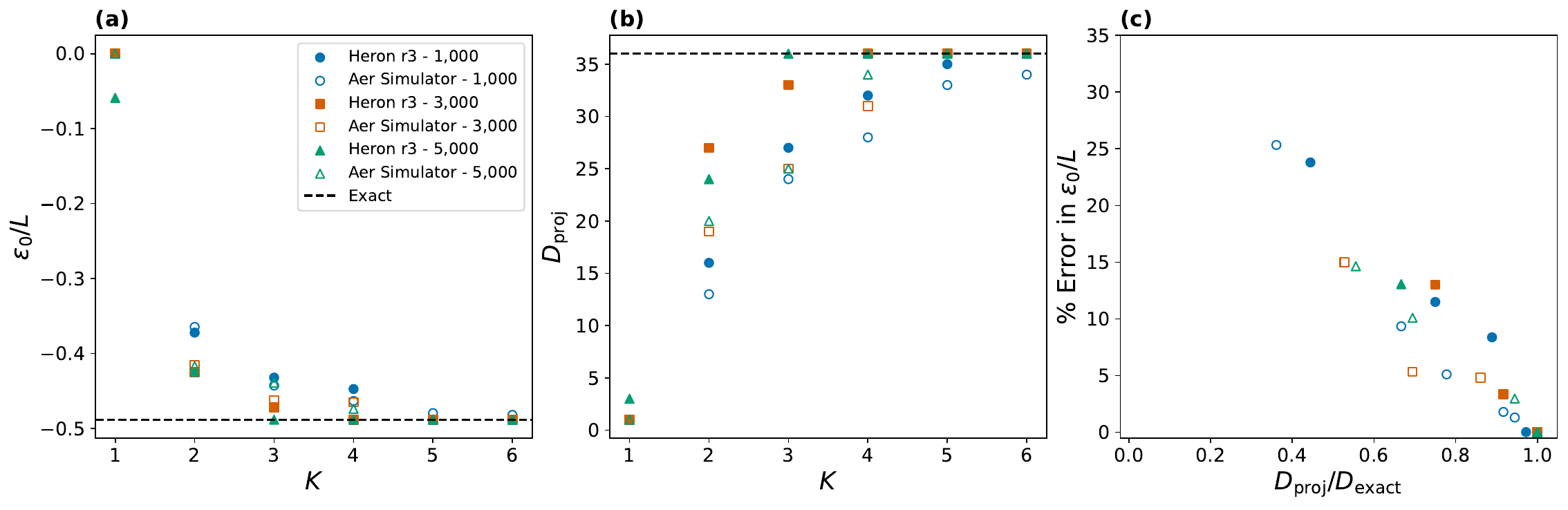}
    \caption{SKQD calculation for the $L=4$ lattice chain using Heron r3 and the Aer Simulator.}
    \label{fig:4site_calc_heron}
\end{figure*}

\begin{figure*}[htbp]
    \centering
    \includegraphics[width=\textwidth]{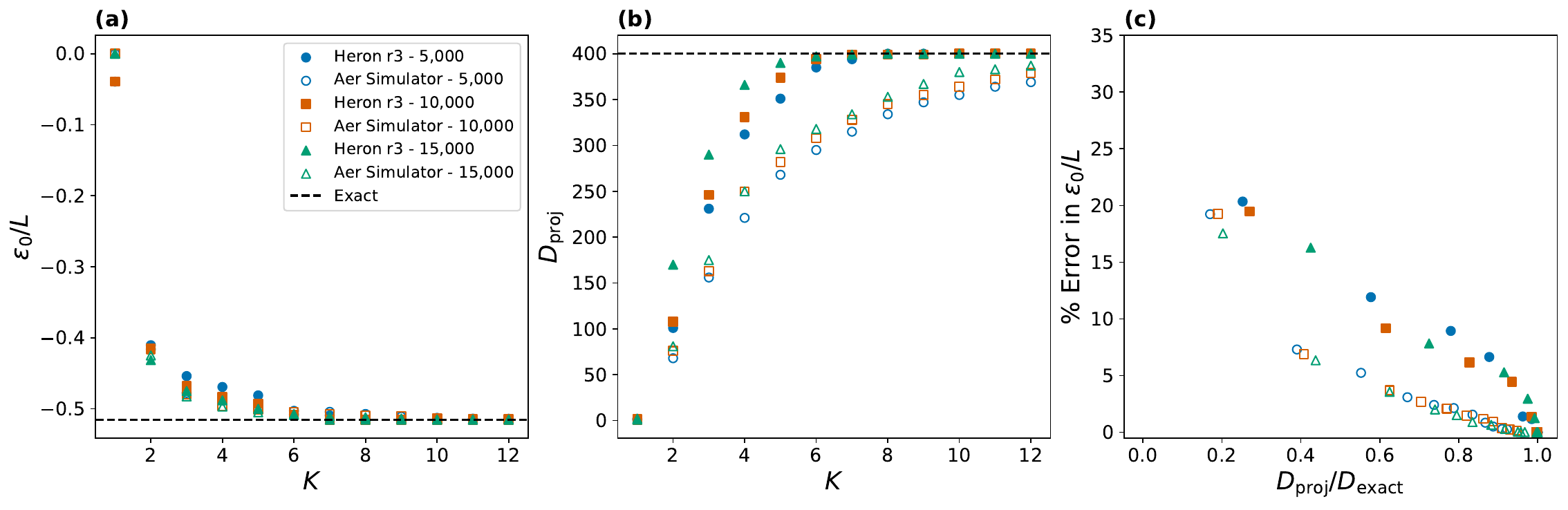}
    \caption{SKQD calculation for the $L=6$ lattice chain using Heron r3 and the Aer Simulator.}
    \label{fig:6site_calc_heron}
\end{figure*}

\begin{figure*}[htbp]
    \centering
    \includegraphics[width=\textwidth]{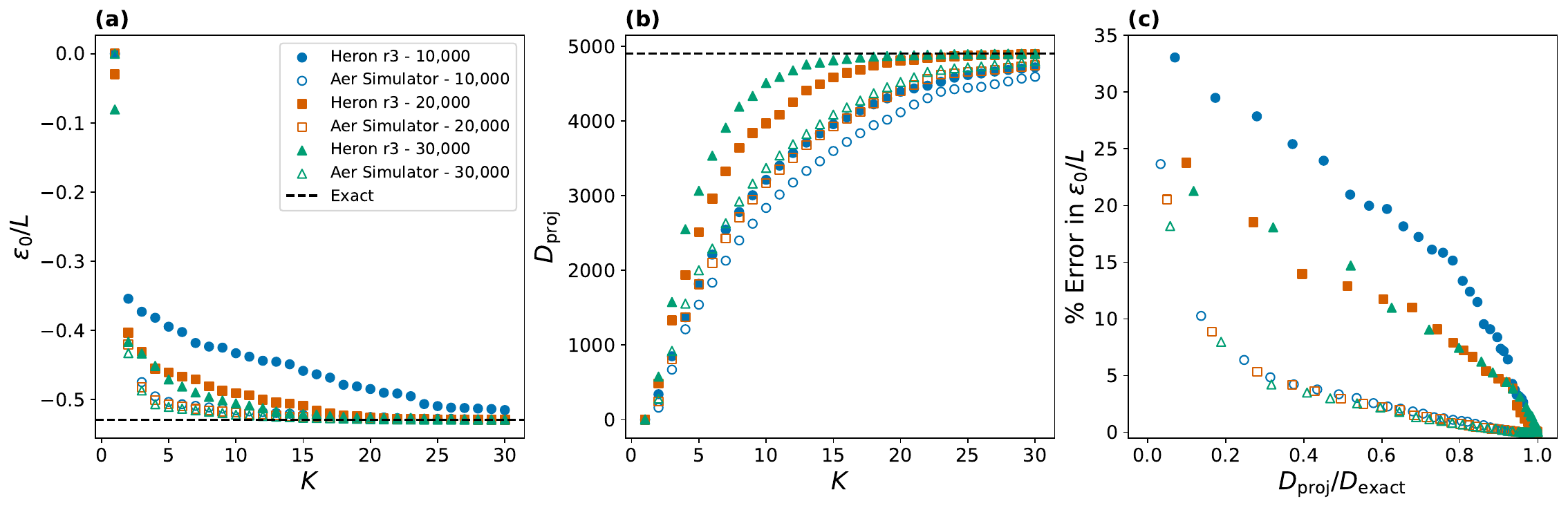}
    \caption{SKQD calculation for the $L=8$ lattice chain using Heron r3 and the Aer Simulator.}
    \label{fig:8site_calc_heron}
\end{figure*}

We have also performed similar calculations using the Heron r3 processor; see Fig.~\ref{fig:4site_calc_heron} for $L=4$, Fig.~\ref{fig:6site_calc_heron} for $L=6$, and Fig.~\ref{fig:8site_calc_heron} for $L=8$. We observe the same trends as for Nighthawk r2, however, at $L=8$ there is a notable effect of the shot count on the relative error [Fig.~\ref{fig:8site_calc_heron}(c)] we have not seen using Nighthawk r2 [c.f. Fig.~3(c) in the main text]. Specifically, on Heron r3 there is a large jump in the hardware gap when raising the shot count from $10,000$ to $20,000$, above which it stabilizes. This may point to there being a minimal viable shot count, whose value may be architecture or noise-dependent.



\bibliography{QC.bib}